\documentclass[a4paper,UKenglish,cleveref, autoref, thm-restate]{lipics-v2021}

\hideLIPIcs  
\nolinenumbers 

\title{A Linear-Time 2-Approximation for Shortest Common Superstring} 

\author{Ryosuke Yamano}{Department of Computer Science, Graduate School of Information Science and Technology, The University of Tokyo, Japan \and Division of Medical Data Informatics, Human Genome Center, Institute of Medical Science, The University of Tokyo, Japan}{ryoyamano15@g.ecc.u-tokyo.ac.jp}{https://orcid.org/0009-0002-1683-5179}{}
\author{Tetsuo Shibuya}{Division of Medical Data Informatics, Human Genome Center, Institute of Medical Science, The University of Tokyo, Japan}
{tshibuya@hgc.jp}{https://orcid.org/0000-0003-1514-5766}{}

\authorrunning{R. Yamano and T. Shibuya} 

\Copyright{Ryosuke Yamano and Tetsuo Shibuya} 



\category{} 

\relatedversion{} 

\funding{This work was supported by MEXT KAKENHI Grant Number 23K28035.}

\newcommand{\OPT}{\operatorname{OPT}}
\newcommand{\Pre}{\operatorname{Pre}}
\newcommand{\Suf}{\operatorname{Suf}}

\EventEditors{John Q. Open and Joan R. Access}
\EventNoEds{2}
\EventLongTitle{42nd Conference on Very Important Topics (CVIT 2016)}
\EventShortTitle{CVIT 2016}
\EventAcronym{CVIT}
\EventYear{2016}
\EventDate{December 24--27, 2016}
\EventLocation{Little Whinging, United Kingdom}
\EventLogo{}
\SeriesVolume{42}
\ArticleNo{23}

\begin{document}

\maketitle

\begin{abstract}
In the Shortest Common Superstring (SCS) problem, given a set of strings, the objective is to find a shortest string containing every input string as a substring.
The classical greedy algorithm admits a linear-time implementation and was long conjectured to be a 2-approximation. However, this conjecture was recently refuted, and the approximation ratio of the greedy algorithm is now known to lie between 2.4 and 3. Meanwhile, OpenAI recently presented a polynomial-time 2-approximation for SCS, whose direct implementation requires at least cubic time in the worst case.
In this paper, we present the first linear-time 2-approximation algorithm for SCS.
Thus, although the Greedy Superstring Conjecture is false, we achieve the combination of linear running time and a factor-2 approximation that the conjecture would have implied.
\end{abstract}

\section{Introduction}

The shortest common superstring (SCS) problem is a
fundamental problem in string algorithms and combinatorial
optimization, which can be formulated as follows.

\begin{definition}[Shortest Common Superstring (SCS)]
\label{def:scs}
Given a finite set $S$ of strings, find a string of
minimum length that contains every member of $S$
as a substring.
\end{definition}
Among the many applications of SCS~\cite{Gevezes2014},
a prominent example is genome
assembly~\cite{li1990towards,KececiogluMyers1995},
which aims to reconstruct an entire genome from short
DNA sequences, called \emph{reads}.
SCS provides an idealized model of genome assembly
under the assumption of error-free reads.
Since SCS is NP-hard~\cite{Gallant1980} and even
APX-hard~\cite{Blum1994}, considerable effort has
been devoted to developing polynomial-time
approximation algorithms for SCS~\cite{TengYao1997,
ArmenStein1998,Breslauer1997,Sweedyk1999,
Kaplan2005,Mucha2013}.

In particular, the approximation ratio of the classical
greedy algorithm (\textsf{GREEDY}), which repeatedly
merges an ordered pair of strings with maximum overlap,
has been extensively studied~\cite{TarhioUkkonen1988,
Blum1994,KaplanShafrir2005,Nikolaev2021,
Englert2022,Englert2023}.
One reason for the enduring interest in \textsf{GREEDY}
is its linear-time implementation due to
Ukkonen~\cite{Ukkonen1990}.
Such efficiency is particularly important in applications
such as genome assembly.
The human genome, for example, consists of approximately
three billion base pairs, and the total length of the reads
can be considerably larger.
At this scale, even quadratic time can be prohibitive,
making linear running times highly desirable.

The long-standing \emph{Greedy Superstring Conjecture}%
~\cite{TarhioUkkonen1988} asserted that \textsf{GREEDY}
achieves an approximation ratio of $2$.
The conjecture was particularly appealing because it
would have implied a linear-time $2$-approximation
algorithm for SCS.
After nearly four decades, however, the conjecture
was refuted, and the approximation ratio of
\textsf{GREEDY} is now known to lie between $2.4$
and $3$~\cite{shibata2026greedysuperstringconjecturefalse}.
Another linear-time algorithm,
\textsf{TGREEDY}~\cite{Blum1994,Ukkonen1990,CazauxRivals2016},
greedily constructs a maximum-weight cycle cover
of the overlap graph, whose vertices are input strings
and whose edge weights are overlap lengths.
It then opens each cycle to obtain a representative
string and applies \textsf{GREEDY} to these strings.
Under worst-case tie-breaking, its approximation ratio
lies between $2.4$ and $2.5$~\cite{shibata2026greedysuperstringconjecturefalse}.

To the best of our knowledge, no subquadratic-time
algorithm achieving an approximation ratio below $2.5$
was previously known for SCS.
Replacing the second stage of \textsf{TGREEDY} with
a $2/3$-approximation algorithm for the maximum
asymmetric traveling salesman problem
(MAX-ATSP)~\cite{Kaplan2005,Paluch2012}
yields a $7/3$-approximation algorithm for
SCS~\cite{shibata2026greedysuperstringconjecturefalse}.
However, even the combinatorial approach based on
maximum-weight perfect matching~\cite{Paluch2012}
requires $\Omega(n^2)$ time in the worst case
to explicitly construct the auxiliary graph.
More recently, OpenAI~\cite{OAI:A-Polynomial-Time-2-Approximation-for-Shortest-Common-Superstring-September-24-2026}
presented the first polynomial-time $2$-approximation
algorithm for SCS.
However, the implementation described therein requires
$\Omega(n^3)$ time in the worst case, as it enumerates
all candidate periods for every distinct substring
of the input strings.

This raises a natural question:
\begin{quote}
    \emph{Can we achieve a $2$-approximation for SCS
    in linear time?}
\end{quote}

In this paper, we answer this question affirmatively.
We present the first linear-time $2$-approximation
algorithm for SCS, achieving the combination of approximation
guarantee and running time originally anticipated
by the Greedy Superstring Conjecture.

\begin{theorem}
For strings of total length $n$ over an integer
alphabet $\Gamma\subseteq[1,n^{O(1)}]$, there is
an $O(n)$-time $2$-approximation algorithm for SCS.
\end{theorem}

We follow OpenAI's general framework~\cite{OAI:A-Polynomial-Time-2-Approximation-for-Shortest-Common-Superstring-September-24-2026}
of constructing a balanced multigraph in the
hierarchical graph and connecting its components
at bounded additional cost.
Our main contribution is to substantially simplify
both steps and implement them in linear time.

In the first step, OpenAI computes lower bounds on
substring occurrence counts in any common superstring
and derives edge multiplicities from these bounds.
This computation considers all periods of all
substrings of the input strings.
Our simpler periodicity rule considers only the
minimum periods of borders of the input strings
(see \cref{fig:cycle-construction}).
We thus determine edge multiplicities directly and
use occurrence counts only in the analysis.

In the second step, OpenAI rearranges closed walks
into ordered layers and uses the occurrence bounds
from the first step to plan connections between layers.
OpenAI explicitly resolves directed cycles in these
plans by canceling selected connections and
reallocating their budgets.
Our periodicity rule directly identifies edges for
connecting cycles, allowing us to use any cycle
decomposition of the balanced multigraph without
rearranging the cycles into layers.
We construct a directed star forest on these cycles
and add a single closed walk per star
(see \cref{fig:cycle-connection}).
We prove that these walks
suffice to connect all cycles to the empty string,
eliminating the need for a separate cycle-resolution
procedure.

\section{Preliminaries}
A \emph{common superstring} of a set $T$ of strings
is a string containing every member of $T$ as a substring.
Let $\OPT(S)$ denote the length of a shortest common
superstring of $S$ and $n = \sum_{s \in S}|s|$
the total input length.
We consider strings over an integer alphabet
$\Gamma \subseteq [1,n^{O(1)}]$.
By renumbering the characters using radix sort in $O(n)$ time,
we may assume that $\Gamma \subseteq [1,n]$.
We denote the empty string by $\varepsilon$.
By linear-time preprocessing~\cite{Ukkonen1990,Fici2016},
we may assume that $S$ is \emph{substring-free},
i.e., no string in $S$ is a substring of another.
We index finite strings from $0$ and use the half-open
substring notation $w[i:j)=w[i]\cdots w[j-1]$.
A positive integer $p\leq |w|$ is a \emph{period} of $w$
if $w[i]=w[i+p]$ for all $0\leq i<|w|-p$.
For a nonempty string $u$, let $u^\infty$ denote the
bi-infinite periodic string indexed by $\mathbb{Z}$,
where $(u^\infty)[i]=u[i\bmod |u|]$.
A \emph{border} of $w$ is a string that is both a prefix
and a suffix of $w$, including $\varepsilon$ and $w$ itself.
For nonempty $w$, let $\operatorname{border}(w)$ denote
its longest border shorter than $w$.
The \emph{suffix array} of a string $w$ lists the starting
positions of its suffixes in lexicographic order.
A \emph{longest common extension} (LCE) query at positions
$i$ and $j$ returns the length of the longest common prefix
of the suffixes starting at $i$ and $j$.
For a string of length $m$ over an integer alphabet
$[1,m^{O(1)}]$, the suffix array and a data structure
supporting $O(1)$-time LCE queries can be constructed
in $O(m)$ time~\cite{Karkkainen2006,Fischer2006}.
We use a variant of the hierarchical graph
introduced in~\cite{GOLOVNEV2014421}.

\begin{definition}[Hierarchical graph]
The hierarchical graph of $S$ is a directed graph whose
vertices are all substrings of strings in $S$,
including $\varepsilon$.
It contains an \emph{up-edge} of cost~$1$ for appending
a character and a \emph{down-edge} of cost~$0$ for deleting
the first character.
\end{definition}

SCS is equivalent to finding a minimum-cost closed walk
in the hierarchical graph visiting $\varepsilon$ and
every vertex in $S$.
Starting at $\varepsilon$ and outputting the character
appended at each up-edge traversal yields a common
superstring whose length equals the cost of the walk.

\section{Overview of Our Linear-Time 2-Approximation Algorithm}
\label{sec:overall-overview}

Our algorithm constructs a closed walk in the hierarchical
graph that visits $\varepsilon$ and every vertex in $S$
in two main steps, as outlined in \cref{fig:algorithm-overview}.

\begin{figure}[htbp]
    \centering
    \setlength{\fboxsep}{6pt}
    \fbox{%
    \begin{minipage}{\dimexpr\linewidth-2\fboxsep-2\fboxrule\relax}
        \begin{enumerate}
            \item Construct a collection of cycles in the
            hierarchical graph that collectively visit every
            input string.
            The total cost $W$ of these cycles satisfies
            $W \leq \OPT(S)$.

            \item Add closed walks of total cost at most $W$
            to connect all the constructed cycles to $\varepsilon$.
            This yields a closed walk that visits $\varepsilon$
            and every input string, with a total cost of at most
            $2W \leq 2\OPT(S)$.
        \end{enumerate}
    \end{minipage}%
    }
    \caption{Overview of our algorithm.}
    \label{fig:algorithm-overview}
\end{figure}

In \cref{sec:cycle-construction}, we describe how to
construct the collection of cycles in Step~1, and in
\cref{sec:cycle-connection}, how to connect them in Step~2.
The resulting multigraph is \emph{balanced}, i.e.,
every vertex has equal indegree and outdegree,
and all non-isolated vertices are connected to
$\varepsilon$.
Thus, it admits an Euler tour visiting $\varepsilon$
and every vertex in $S$.
Since it contains at most $2W$ up-edges and as many
down-edges, the tour can be computed in $O(n)$ time \cite{Hierholzer1873}.
This yields a common superstring of length at most
$2W\leq 2\OPT(S)$.

\section{Constructing a Collection of Cycles}
\label{sec:cycle-construction}
Let $\Pre(S)$ and $\Suf(S)$ denote the sets of
prefixes and suffixes of strings in $S$, respectively.
For each nonempty vertex $w$, let $u(w)$ and $d(w)$
denote the multiplicities of the up-edge entering $w$
and the down-edge leaving $w$, respectively.
We set $u(w)=d(w)=0$ for every nonempty string
$w\notin\Pre(S)\cup\Suf(S)$.
We choose these multiplicities to obtain a balanced
multigraph, and decompose it into cycles
(see \cref{fig:cycle-construction}).

\begin{figure}[htbp]
\centering
\fbox{%
\begin{minipage}{\dimexpr\linewidth-2\fboxsep-2\fboxrule\relax}
\begin{enumerate}
    \item Process the nonempty strings in $\Pre(S)\cup\Suf(S)$
    in nonincreasing order of length.
    For each $w$, choose the smallest
    nonnegative integers $u(w)$ and $d(w)$ such that
    the indegree and outdegree of $w$ are equal,
    subject to $d(w)\geq 1$ in either of the following cases:
    \begin{itemize}
    \item \emph{Input rule.} $w\in S$.
    \item \emph{Periodicity rule.}
    $w\notin S$ and there exists a border $y$
    of an input string with $\operatorname{border}(y)=w$
    such that, letting $p=|y|-|w|$ and
    $A=(y[0:p))^\infty$, the following conditions hold:
    \begin{enumerate}
        \item $d(y)>0$;
        \item $d(y[0:i))=0$ for all $|w|<i<|y|$;
        \item $u(A[i:j)c)=0$ for all
        $i\leq 0$, $j\geq |w|$, and $c\neq A[j]$.
    \end{enumerate}
\end{itemize}

    \item Decompose the resulting balanced multigraph
    into cycles.
\end{enumerate}
\end{minipage}%
}
\caption{Constructing cycles covering $S$ with total cost $W\leq\OPT(S)$.}
\label{fig:cycle-construction}
\end{figure}

In \cref{sec:cycle-construction-correctness-cost}, we show
that the resulting multigraph is balanced, and that its total cost satisfies $W\leq\OPT(S)$.
Since $d(w)\geq 1$ for every $w\in S$, it thus
admits a cycle decomposition covering every vertex
in $S$.
In \cref{sec:linear-time-cycle-construction}, we show
that the procedure runs in linear time.

\subsection{Correctness and Cost}
\label{sec:cycle-construction-correctness-cost}
We first show that the multigraph constructed in
\cref{fig:cycle-construction} is balanced.
Since Step~1 ensures equal indegree and outdegree
at every nonempty vertex in $\Pre(S)\cup\Suf(S)$,
it suffices to show that no edge of positive
multiplicity is incident to a vertex outside
$\Pre(S)\cup\Suf(S)$.
The balance of $\varepsilon$ then follows since
the total indegree equals the total outdegree.

\begin{lemma}
\label{lem:positive-multiplicity}
For every nonempty string $w\in\Pre(S)\cup\Suf(S)$,
we have
$u(w)>0\Rightarrow w\in\Pre(S)$ and
$d(w)>0\Rightarrow w\in\Suf(S)$.
\end{lemma}
\begin{proof}
We proceed by induction in the order in which
the strings are processed.
If both $u(w)$ and $d(w)$ are positive, minimality
implies that either the input rule or the periodicity
rule requires $d(w)\geq 1$.
In either case, $w\in\Pre(S)\cap\Suf(S)$.
If $u(w)>0$ and $d(w)=0$, the balance condition
at $w$ implies that $u(wc)>0$ for some $c\in\Gamma$.
By the induction hypothesis, $wc\in\Pre(S)$
and hence $w\in\Pre(S)$.
The case $u(w)=0$ and $d(w)>0$ is symmetric.
\end{proof}

By \cref{lem:positive-multiplicity}, both endpoints
of every up-edge of positive multiplicity belong
to $\Pre(S)$, and both endpoints of every down-edge
of positive multiplicity belong to $\Suf(S)$.
Thus, every vertex outside $\Pre(S)\cup\Suf(S)$
is isolated, and the resulting multigraph is balanced.

We next show that the total cost $W$ of the resulting
multigraph satisfies $W\leq\OPT(S)$.
For each nonempty string $w$, define
$m(w)=\sum_{v\in\Gamma^*}d(wv)$.
In other words, $m(w)$ is the total multiplicity of
down-edges leaving vertices with prefix $w$.
We first establish the following identity using
the balance condition at each vertex.

\begin{lemma}
\label{lem:balance-identity}
For every nonempty string $w$, $\sum_{x\in\Gamma^*}u(xw)=\sum_{y\in\Gamma^*}d(wy)$.
\end{lemma}
\begin{proof}
Summing the degree equalities for $xwy$ over
$x,y\in\Gamma^*$ yields
\[
    \sum_{x,y\in\Gamma^*}
    \left(u(xwy)-\sum_{c\in\Gamma}u(xwyc)\right)
    =
    \sum_{x,y\in\Gamma^*}
    \left(d(xwy)-\sum_{c\in\Gamma}d(cxwy)\right).
\]
Canceling terms with $y\neq\varepsilon$ on the left
and $x\neq\varepsilon$ on the right proves the identity.
\end{proof}
Since each cycle contains equally many up-edges and
down-edges, and every nonempty string has a unique
first character, we have
\begin{equation} \label{eq:W-def}
    W=\sum_w u(w)=\sum_w d(w)=\sum_{c\in\Gamma}m(c).
\end{equation}
We next show that $w$ occurs at least $m(w)$ times
in any common superstring of $S$.

\begin{lemma}
\label{lem:occurrence-lower-bound}
For any common superstring $T$ of $S$ and nonempty string
$w$, we have $m(w)\leq N_T(w)$, where $N_T(w)$ counts occurrences
of $w$ in $T$, allowing overlaps.
\end{lemma}

\begin{proof}
By the definition of $m$ and \cref{lem:balance-identity},
we have
\begin{equation}
\label{eq:m-decomposition}
    m(w)=u(w)+\sum_{c\in\Gamma}m(cw)
        =d(w)+\sum_{c\in\Gamma}m(wc).
\end{equation}
Let $\Delta(w)=N_T(w)-m(w)$ and let $I_{\mathrm{pre}}(w),I_{\mathrm{suf}}(w)\in\{0,1\}$
indicate whether $T$ begins and ends with $w$, respectively.
By considering left and right extensions of occurrences, we have
\begin{equation}
\label{eq:occurrence-decomposition}
    N_T(w)=I_{\mathrm{pre}}(w)+\sum_{c\in\Gamma}N_T(cw), \quad
    N_T(w)=I_{\mathrm{suf}}(w)+\sum_{c\in\Gamma}N_T(wc).
\end{equation}
Subtracting \eqref{eq:m-decomposition} from
\eqref{eq:occurrence-decomposition} yields
\begin{equation}
\label{eq:delta-decomposition}
    \Delta(w)+u(w)=I_{\mathrm{pre}}(w)+\sum_{c\in\Gamma}\Delta(cw), \quad
    \Delta(w)+d(w)=I_{\mathrm{suf}}(w)+\sum_{c\in\Gamma}\Delta(wc).
\end{equation}

We prove $\Delta(w)\geq 0$ by induction on decreasing
string length.
If $|w|>|T|$, then $\Delta(w)=0$.
If $w\in S$, then $m(w)=d(w)=1\leq N_T(w)$, since $S$
is substring-free and the multiplicities are minimal.
Otherwise, if $u(w)=0$ or $d(w)=0$, the claim follows from
\eqref{eq:delta-decomposition} and the induction hypothesis.
In the remaining case, by minimality, $d(w)=1$, and the
periodicity rule in Step~1 of \cref{fig:cycle-construction}
provides a string $y$ with $\operatorname{border}(y)=w$.
Let $p=|y|-|w|$ and $A=(y[0:p))^\infty$.
Since $p$ is a period of $y$, we have
$A[0:|w|)=w$ and $A[0:|y|)=y$.
The rule ensures that $d(y)>0$, $d(A[0:r))=0$
for $|w|<r<|y|$, and $u(A[i:j)c)=0$
for $i\leq 0$, $j\geq |w|$, and $c\neq A[j]$.
For $r\geq |w|$, define
\[
    f(r)=I_{\mathrm{suf}}(A[0:r))+\sum_{c\neq A[r]}\Delta(A[0:r)c).
\]
By the induction hypothesis, $f(r)$ is a nonnegative integer.
Moreover, \eqref{eq:delta-decomposition} gives
\begin{equation}
\label{eq:periodic-difference}
    f(r)=\Delta(A[0:r))+d(A[0:r))-\Delta(A[0:r+1)).
\end{equation}

We claim that $f(r)\geq f(r+p)$ for $r\geq |w|$.
Since $A$ is $p$-periodic, $A[0:r)$ is a suffix of
$A[0:r+p)$, so $I_{\mathrm{suf}}(A[0:r))\geq I_{\mathrm{suf}}(A[0:r+p))$.
Since $r\geq |w|$, the periodicity rule gives
$u(A[i:r)c)=0$ for $c\neq A[r]$ and $-p<i\leq 0$.
By \eqref{eq:delta-decomposition} and the induction hypothesis,
\[
    \Delta(A[i:r)c)
    =I_{\mathrm{pre}}(A[i:r)c)+\sum_{b\in\Gamma}\Delta(bA[i:r)c)
    \geq\Delta(A[i-1:r)c).
\]
Iterating this inequality gives
\[
    \Delta(A[0:r)c)\geq\Delta(A[-p:r)c)
    =\Delta(A[0:r+p)c).
\]
Since $A[r]=A[r+p]$, this proves the claim.
Summing \eqref{eq:periodic-difference} over
$|y|\leq r\leq |T|$ yields
\[
    \sum_{r=|y|}^{|T|}f(r)
    =\Delta(y)+\sum_{r=|y|}^{|T|}d(A[0:r))
    \geq 1,
\]
since $\Delta(A[0:|T|+1))=0$, $d(y)>0$,
and $\Delta(y)\geq 0$.
Thus, $f(r)\geq 1$ for some $r\geq |y|$.
Since $|y|-|w|=p$, iterating $f(r)\geq f(r+p)$
gives $f(r')\geq 1$ for some $|w|\leq r'<|y|$.
Hence,
\[
    1\leq\sum_{r=|w|}^{|y|-1}f(r)
    =\Delta(w)+1-\Delta(y),
\]
where the equality follows from \eqref{eq:periodic-difference},
$d(w)=1$, and the rule $d(A[0:r))=0$ for $|w|<r<|y|$.
Consequently, $\Delta(w)\geq\Delta(y)\geq 0$.
\end{proof}
We are now ready to establish the desired cost bound.

\begin{lemma}
\label{lem:cycle-cost}
The collection of cycles constructed in
\cref{fig:cycle-construction} has total cost
$W\leq\OPT(S)$.
\end{lemma}
\begin{proof}
Let $T$ be a shortest common superstring of $S$.
By \eqref{eq:W-def} and \cref{lem:occurrence-lower-bound},
we have
\[
    W=\sum_{c\in\Gamma}m(c)
    \leq\sum_{c\in\Gamma}N_T(c)
    =|T|=\OPT(S).
    \qedhere
\]
\end{proof}

\subsection{Linear Time Implementation}
\label{sec:linear-time-cycle-construction}
Step~2 of \cref{fig:cycle-construction} can be performed
in time linear in the number of vertices and edges of
the balanced multigraph by traversing unused edges and
extracting a cycle whenever a vertex on the current
walk is revisited.
Since $|\Pre(S)\cup\Suf(S)|=O(n)$,
the multigraph has $O(n)$ non-isolated vertices.
It contains $W$ up-edges and as many down-edges, counting
multiplicities, where $W\leq\OPT(S)\leq n$.
Thus, Step~2 takes $O(n)$ time, and we focus on
the time complexity of Step~1.

\subparagraph*{Assigning IDs to $\Pre(S)\cup\Suf(S)$}
We concatenate the input strings using distinct separators
outside $\Gamma$ and construct the suffix array~\cite{Karkkainen2006}
and a constant-time longest common extension (LCE) data
structure~\cite{Fischer2006} in $O(n)$ time.
We represent each prefix and suffix of each input string
by its starting position and length.
We scan the suffix array, appending all prefixes and suffixes
starting at each visited position to buckets by length.
Thus, the strings in each bucket are in lexicographic order,
and equal strings can be identified by comparing adjacent
ones using constant-time LCE queries.
Since there are $O(n)$ representations in total,
assigning IDs to all strings in $\Pre(S)\cup\Suf(S)$
takes $O(n)$ time.
We construct a subgraph of the hierarchical graph on
$\Pre(S)\cup\Suf(S)$ in $O(n)$ time by connecting consecutive
prefixes with up-edges and consecutive suffixes with
down-edges for each input string, identifying vertices
with the same ID.
We then assign edge multiplicities to obtain a balanced
multigraph.

\subparagraph*{Computing Edge Multiplicities}
Let $D(w)$ and $U(w)$ denote the total multiplicities
of the incoming down-edges and outgoing up-edges of $w$,
respectively.
Let $g(w)=1$ if Step~1 of \cref{fig:cycle-construction}
requires $d(w)\geq 1$, and $g(w)=0$ otherwise.
Processing vertices in nonincreasing order of length,
we compute
\[
    d(w)=\max\{D(w)-U(w),g(w)\}, \quad
    u(w)=d(w)+U(w)-D(w).
\]
We maintain $D$ and $U$ by propagating each computed
multiplicity to the shorter endpoint of its edge.
Thus, given $g(w)$, both $u(w)$ and $d(w)$ can be
computed in constant time.
It remains to show that all values of $g$ can be
computed in $O(n)$ time.

\subparagraph*{Evaluating the Periodicity Rule}
For each $s\in S$, we enumerate its nonempty borders
in decreasing order of length by comparing the IDs of
its equal-length prefixes and suffixes in $O(|s|)$ time.
For each pair $(y,w)$ of consecutive borders, we have
$\operatorname{border}(y)=w$.
Conditions~(a) and~(b) of the periodicity rule can
be checked in $O(|y|-|w|)$ time.
Since the sum of these length differences is at most $|s|$,
the total time over all input strings is $O(n)$.
It remains to test condition~(c) in $O(n)$ total time.

\subparagraph*{Testing Condition~(c)}
Let $p=|y|-|w|$ and $A=(y[0:p))^\infty$.
Condition~(c) requires that $u(A[i:j)c)=0$ for all
$i\leq 0$, $j\geq |w|$, and $c\neq A[j]$.
For each pair $(y,w)$, we enumerate the $p$ rotations
$\beta_t=A[-t:p-t)$ for $0\leq t<p$.
For each rotation $\beta$, we compute the longest
prefix $Y(\beta)$ of $\beta^\infty$ in $\Pre(S)$.
We distinguish two cases: (i) $|Y(\beta)|<p$ and
(ii) $|Y(\beta)|\geq p$.

\begin{romanenumerate}
    \item For each pair $(y,w)$, we construct $A[0:2p)$
containing all $p$ rotations.
Since $\sum_{(y,w)}p=O(n)$, we concatenate these strings
and the input strings using distinct separators and construct
the suffix array and an LCE data structure in $O(n)$ time.
We mark the starting positions of the input strings
in the suffix array.
For each rotation $\beta$, we compute its LCE with
the nearest marked position on either side, capped at $p$.
Two scans suffice to find these positions.
If the maximum is below $p$, this gives $Y(\beta)$.

    \item For each $s\in S$ and $1\leq k\leq |s|$, we compute
the longest prefix of $s$ matching $(s[0:k))^\infty$
by adding $k$ to the LCE length between the starting
position of $s$ and that of $s[k:|s|)$.
For each prefix ID of $s[0:k)$, we store the ID of
the longest prefix obtained in this way.
If the maximum in Case~(i) equals $p$, then
$\beta\in\Pre(S)$, and we retrieve $Y(\beta)$ using
its prefix ID.
Since there are $O(n)$ rotations and prefixes in total,
all $Y(\beta)$ can be computed in $O(n)$ time.
\end{romanenumerate}

Using $Y(\beta)$, we next compute $M(\beta)$ for each
rotation $\beta$, defined as the maximum length of a
nonempty prefix of $\beta^\infty$ from which a
positive-multiplicity up-edge appends a character
different from the next character of $\beta^\infty$,
or $-1$ if no such edge exists.
Condition~(c) holds for a pair $(y,w)$ if and only if
$M(\beta_t)<|w|+t$ for all $0\leq t<p$.
We maintain $M(\beta)$ during multiplicity computation
as follows.

\begin{enumerate}
    \item Initialize $M(\beta)=-1$ for all $\beta$ and
    a list $L(v)=\{\beta\mid Y(\beta)=v\}$ for $v\in\Pre(S)$.

    \item For each positive length $\ell$ in decreasing order:
    \begin{itemize}
        \item For each $v\in\Pre(S)$ of length $\ell$,
        if $U(v)>0$, set $M(\beta)=\ell$ for all
        $\beta\in L(v)$ and clear $L(v)$.
        For each $z=vc\in\Pre(S)$ with $c\in\Gamma$,
        if $U(v)>u(z)$, set $M(\beta)=\ell$ for all
        $\beta\in L(z)$ and clear $L(z)$;
        otherwise, concatenate $L(z)$ to $L(v)$.

        \item Compute $u(w)$ and $d(w)$ for all
        $w\in\Pre(S)\cup\Suf(S)$ of length $\ell$.
    \end{itemize}
\end{enumerate}

Each list $L(v)$ contains rotations $\beta$ whose
$M(\beta)$ is undetermined and whose periodic strings
$\beta^\infty$ have $v$ as a prefix.
For rotations initially in $L(v)$, any positive
up-edge leaving $v$ causes a mismatch, since $Y(\beta)=v$.
For rotations in $L(z)$ with $z=vc$, a mismatch at $v$
exists if and only if $U(v)>u(z)$.
Since vertices are processed in nonincreasing order
of length, the first detected mismatch determines
the maximum length $M(\beta)$.
When processing $w$, all up-edges leaving vertices
of length at least $|w|$ have already been examined.
Hence, if $M(\beta_t)$ is still undetermined,
we have $M(\beta_t)<|w|$, which does not violate
condition~(c).

Each prefix and up-edge is examined once, each rotation
is assigned its final value of $M$ at most once, and list
concatenation takes $O(1)$ time.
Hence, maintaining $M$ takes $O(n)$ total time.
Testing each pair $(y,w)$ takes $O(p)$ time.
Since the sum of the period lengths is $O(n)$,
all tests take $O(n)$ total time.

\section{Connecting the Cycles}
\label{sec:cycle-connection}

Let $\mathcal{C}$ denote the collection of cycles
constructed in \cref{sec:cycle-construction}.
For each $C\in\mathcal{C}$, let $p_C$ denote its cost,
i.e., the number of up-edges in $C$.
We call $C$ \emph{long} if every vertex on $C$ has
length greater than $p_C$, and \emph{short} otherwise.
In the balanced multigraph constructed
in \cref{sec:cycle-construction}, $u(w)$ and $d(w)$
denote the multiplicities of the up-edge entering $w$
and the down-edge leaving $w$, respectively,
for each nonempty vertex $w$.
For two vertices $v$ and $w$, let $v\leadsto w$ denote
the walk that retains the longest suffix of $v$ that
is a prefix of $w$ by traversing down-edges, then
appends the missing characters of $w$ via up-edges.

As outlined in \cref{fig:cycle-connection},
we first construct records for certain borders of
the input strings.
Each record consists of an edge and an integer,
which determine a potential connection to another
cycle and a representative vertex on the current
cycle, respectively.
We then construct a directed star forest $\mathcal{F}$
with vertex set $\mathcal{C}$.
We call its edges \emph{arcs} to distinguish them
from edges of the hierarchical graph.
During this construction, for each cycle $C$ processed,
we select a representative vertex $T_C$ on $C$
and a vertex $U_C$ in the hierarchical graph.
Using these vertices, we construct a closed walk
for each weakly connected component of $\mathcal{F}$
at a cost not exceeding the total cost of its cycles.

We show that the procedure in \cref{fig:cycle-connection} connects
all cycles in $\mathcal{C}$ to $\varepsilon$ at an
additional cost of at most $W$ in \cref{sec:connectivity-and-cost}, and that the procedure runs in linear time in \cref{sec:cycle-connection-linear-time}.

\begin{figure}[t]
\centering
\setlength{\fboxsep}{6pt}%
\fbox{%
\begin{minipage}{\dimexpr\linewidth-2\fboxsep-2\fboxrule\relax}
\begin{enumerate}
    \item \textbf{Construct records.}
For each border $y$ of an input with $d(y)>0$
and $w=\operatorname{border}(y)\neq\varepsilon$, let
$p=|y|-|w|$ and $A=(y[0:p))^\infty$.
Choose an edge copy $e$ in $\mathcal{C}$ of either form
\begin{equation}
\label{eq:record}
    y[0:j)\to y[1:j)
    \quad\text{or}\quad
    A[i:j)\to A[i:j)c
    \quad(i\leq 0,\ c\neq A[j]),
\end{equation}
where $|w|\leq j<|y|$.
Associate the record $(e,|y|-j)$ with $y$.
    \item \textbf{Construct a directed star forest $\mathcal{F}$.}
    Initialize $\mathcal{F}$ with vertex set $\mathcal{C}$
    and no arcs.
    Process the cycles in nondecreasing order of cost,
    skipping non-isolated cycles.
    \begin{itemize}
        \item \emph{Short cycle $C$.}
        Choose a vertex $T_C$ on $C$ of length at most
        $p_C$ and set $U_C=\varepsilon$.

        \item \emph{Long cycle $C$.}
        From the lexicographically smallest down-edge source
        $X$ in $C$, traverse $C$ backwards to the first vertex
        $y$ with a record $(e_C,h)$, possibly $X$ itself.
        From $y$, continue backwards to the source $T_C$
        of the $h$-th up-edge encountered.
        Let $U_C$ be the source of $e_C$ and $B$ the cycle
        containing $e_C$.
        Insert the arc $C\to B$ if
        \[
            (B\text{ is isolated and }|T_C|\leq p_C+p_B)
            \quad\text{or}\quad
            |U_C|>|T_C|+p_C.
        \]
        Upon insertion, associate $T_C$ with $e_C$.
        For the first arc entering $B$, also associate $U_C$
        with $e_C$ and designate $e_C$ as the starting edge of $B$.
    \end{itemize}
    \item \textbf{Add one closed walk per weakly connected
    component of $\mathcal{F}$.}
    \begin{itemize}
        \item \emph{Isolated vertex $C$.}
        Add the closed walk
        $U_C\leadsto T_C\leadsto U_C$.

        \item \emph{Nontrivial star with center $B$.}
        Starting at the designated edge of $B$, list the edges
        with associated vertices in cyclic order as $e_1,\ldots,e_m$.
        Let $V_i^+$ and $V_i^-$ be the longest and shortest
        vertices associated with $e_i$, respectively.
        Add the closed walk
        \[
            \varepsilon
            \leadsto V_1^+\leadsto V_1^-
            \leadsto\cdots
            \leadsto V_m^+\leadsto V_m^-
            \leadsto\varepsilon.
        \]
    \end{itemize}
\end{enumerate}
\end{minipage}%
}
\caption{Connecting the cycles with at most $W$
additional up-edges.}
\label{fig:cycle-connection}
\end{figure}

\subsection{Connectivity and Cost}
\label{sec:connectivity-and-cost}
We first establish several structural properties.

\subparagraph*{Periodic Representation of Cycles}
One traversal of a cycle $C$ appends $p_C$ characters
and deletes $p_C$ leading characters, returning to
the same vertex.
Thus, every vertex $v \in C$ with $|v|\geq p_C$
satisfies $v[0:|v|-p_C)=v[p_C:|v|)$ and hence
has period $p_C$.

Let $A_C$ be the bi-infinite periodic string obtained
by repeating the characters appended by the up-edges
of $C$ in cyclic order.
Since the last $\min\{p_C,|v|\}$ characters of $v$
are the last ones appended during a traversal ending
at $v$, periodicity implies that $v$ admits a window
representation $A_C[a:b)$.
Traversing an up-edge increments $b$ by one,
whereas traversing a down-edge increments $a$ by one.

\subparagraph*{Existence of Records}
We show that the records required in Step~1 of
\cref{fig:cycle-connection} always exist.
Consider conditions~(b) and~(c) of the periodicity rule
in Step~1 of \cref{fig:cycle-construction}.
If both hold, then $d(y)>0$ implies $d(w)>0$ by the
rule, yielding an edge of the first form in
\eqref{eq:record} with $j=|w|$.
If condition~(b) fails, a violating down-edge is
of the first form in \eqref{eq:record}.
If condition~(c) fails, we shift both indices of a
violating up-edge left by a multiple of $p$ so that
$|w|\leq j<|y|$.
By periodicity, this gives the same up-edge in the
second form of \eqref{eq:record}.

\subparagraph*{Finding a Record on a Long Cycle}
We first establish a sufficient condition for a vertex
on a long cycle to have a record.

\begin{lemma}
\label{lem:vertex-record}
Let $C$ be a long cycle.
Every vertex $w$ on $C$ with $u(w),d(w)>0$ has a record.
\end{lemma}
\begin{proof}
Since $u(w),d(w)>0$, minimality implies that either
the input rule or the periodicity rule required $d(w)\geq 1$.
Thus, $w$ is a border of an input string.
Since $w$ has period $p_C<|w|$, it has a nonempty
proper border and hence a record.
\end{proof}
Consider the backward traversal from $X$ in Step~2
of \cref{fig:cycle-connection}.
Let $v$ be the vertex reached just before traversing
the first up-edge backwards.
Since $u(v),d(v)>0$, \cref{lem:vertex-record} implies
that $v$ has a record.
Hence, the traversal encounters a record after
traversing only down-edges.

\subparagraph*{Periodicity of Long Cycles}
We next relate the periodic string $A_C$ of a long
cycle $C$ to the periodic string $A$ used in
the construction of records.

\begin{lemma}
\label{lem:cycle-periodicity}
Let $C$ be a long cycle and $y$ the first vertex with
a record encountered during the backward traversal
from $X$ in Step~2 of \cref{fig:cycle-connection}.
Shift the indices of $A_C$ so that $y=A_C[0:|y|)$.
Then $A_C=A$, where $A$ is defined for $y$ in
Step~1 of \cref{fig:cycle-connection}.
\end{lemma}
\begin{proof}
Since the backward walk from $X$ to $y$ consists
only of down-edges, we have $X=A_C[s:|y|)$
for some $s\geq 0$.
Let $w=\operatorname{border}(y)$ and $p=|y|-|w|$.
Since $y \in C$ has period $p_C$ and minimum period $p$,
we have $p\leq p_C$.

Let $P=X[0:p_C)$.
Since only down-edges increment the left endpoint,
one full traversal of $C$ starting at $X$ yields
all $p_C$ rotations of $P$ as prefixes of down-edge sources.
Since $X$ is lexicographically smallest among these
sources, $P$ is lexicographically smallest among its
rotations.
As a substring of $y$ of length $p_C\geq p$,
$P$ also has period $p$.
Thus, $P$ and its rotation $P[p:p_C)P[0:p)$
agree on their first $p_C-p$ characters.
By the lexicographic minimality of $P$, we obtain
$P[p_C-p:p_C)\leq P[0:p)$.
Comparing $P$ with its rotation starting at $p_C-p$
gives the reverse inequality.
Hence, $P$ coincides with its rotation starting at $p$,
so $A_C$ has period $p$.
Since $y=A_C[0:|y|)$, we obtain
$A_C=(y[0:p))^\infty=A$.
\end{proof}

\subparagraph*{Properties of $T_C$ and $U_C$}
Using \cref{lem:cycle-periodicity}, we represent $T_C$
and $U_C$ as windows in $A_C$ with the same right endpoint.

\begin{lemma}
\label{lem:representative-properties}
Let $C$ be a long cycle processed in Step~2 of
\cref{fig:cycle-connection}.
Write $y=A_C[0:|y|)$ and $X=A_C[s:|y|)$.
Then $T_C=A_C[k:j)$ and $U_C=A_C[i:j)$ for some
$i\leq 0$ and $s-p_C<k\leq 0$.
In particular, one of $T_C$ and $U_C$ is a suffix
of the other, and $|T_C|<|U_C|+p_C$.
\end{lemma}
\begin{proof}
As in the proof of \cref{lem:cycle-periodicity}, let
$y=A_C[0:|y|)$ and $X=A_C[s:|y|)$ for some $s\geq 0$.
Let $(e_C,h)$ be the record of $y$ and set $j=|y|-h$.
Recall from Step~2 of \cref{fig:cycle-connection} that
$U_C$ is the source of $e_C$.
By \eqref{eq:record} and \cref{lem:cycle-periodicity},
we can write $U_C=A_C[i:j)$ for some $i\leq 0$,
taking $i=0$ if $e_C$ is a down-edge.
Similarly, $T_C$ is the source of the $h$-th up-edge
encountered when traversing $C$ backwards from $y$.
Since traversing an up-edge or a down-edge backwards
decrements the right or left endpoint, respectively,
we have $T_C=A_C[k:j)$ for some $k\leq 0$.
Thus, one of $T_C$ and $U_C$ is a suffix of the other.
The forward traversal from $T_C$ to $X$ consists of
$h\leq p_C$ up-edges and $s-k$ down-edges.
Since the down-edge leaving $X$ is not traversed,
we have $s-k<p_C$.
Hence, $|T_C|-|U_C|=i-k<p_C$.
\end{proof}

\subparagraph*{Properties of the Target Cycle}
We next show properties of the cycle $B$ containing $e_C$.

\begin{lemma}
\label{lem:periodic-agreement}
Two bi-infinite strings of periods $p$ and $q$ are
identical if they agree on $p+q$ consecutive characters.
\end{lemma}
\begin{proof}
Let $A$ and $B$ be the two strings, and assume
without loss of generality that
$A[0:p+q)=B[0:p+q)$.
For every $0\leq i<q$, we have $B[i]=A[i]=A[i+p]=B[i+p]$.
By the $q$-periodicity of $B$, we have
$B[i]=B[i+p]$ for all $i\in\mathbb{Z}$.
Thus, both strings have period $p$ and agree on
a full period, so $A[i]=B[i]$ for all $i\in\mathbb{Z}$.
\end{proof}

\begin{lemma}
\label{lem:target-cycle}
Let $C$ be a long cycle processed in Step~2 of
\cref{fig:cycle-connection}, with $X$ and $e_C$
as defined there.
Let $B$ be the cycle containing $e_C$.
Then the following hold.
\begin{romanenumerate}
    \item $B\neq C$.

    \item If $|T_C|>p_C+p_B$, $B$ has a down-edge
    source lexicographically smaller than $X$.

    \item If $e_C$ is an up-edge, then $|U_C|<p_C+p_B$.
    If $e_C$ is a down-edge, then $|U_C|\leq |T_C|$.
\end{romanenumerate}
\end{lemma}
\begin{proof}
Retain the notation from the proof of
\cref{lem:representative-properties}.
We have $X=A_C[s:|y|)$ and $U_C=A_C[i:j)$,
where $i\leq 0\leq s$ and $|y|-p \le j < |y|$.
Since $U_C$ is the source of $e_C$ on $B$,
shift the indices of $A_B$ so that
$U_C=A_B[i:j)=A_C[i:j)$.
Starting at $e_C$, follow $B$ cyclically and let
$Z$ be the source of the down-edge that increments
the left endpoint from $s$ to $s+1$.

We first prove (i).
Suppose $B=C$.
Then $A_B$ and $A_C$ are shifts of the same
$p_C$-periodic string.
Since $C$ is long, they agree on $[i,j)$ of length
$|U_C|>p_C$ and hence coincide everywhere.
If $e_C$ were an up-edge, it would append
$A_B[j]=A_C[j]$, contradicting \eqref{eq:record}.
Thus, $e_C$ is the down-edge
$A_C[0:j)\to A_C[1:j)$.
We show that the right endpoint remains below $|y|$
until reaching $Z$.
Otherwise, reaching $|y|$ would require
$u(A_C[t:|y|))>0$ for some $0<t\leq s$.
Since the forward traversal from $y=A_C[0:|y|)$
to $X=A_C[s:|y|)$ consists only of down-edges
and $X$ itself is a down-edge source,
we also have $d(A_C[t:|y|))>0$.
By \cref{lem:vertex-record}, $A_C[t:|y|)$ has a record,
contradicting the choice of $y$ as the first vertex
with a record encountered backwards from $X$.
Hence, $Z$ is a proper prefix of $X$.
Since $B=C$, this contradicts the lexicographic
minimality of $X$ among the down-edge sources of $C$.

We next prove (ii).
Suppose $|T_C|>p_C+p_B$.
If no mismatch between $A_B$ and $A_C$ occurs during
the traversal of $B$ from $e_C$ to $Z$, then $Z$ is
a proper prefix of $X$ by the same argument as in (i),
proving (ii).
Otherwise, let $t\geq j$ be the position of the first
such mismatch.
If $e_C$ is an up-edge, then $t=j<|y|$.
Otherwise, $t<|y|$ also holds, since reaching $|y|$
without a mismatch would contradict the choice of $y$,
as in (i).
By \cref{lem:representative-properties}, $k>s-p_C$.
Together with $|T_C|>p_C+p_B$, this gives
$|y|>t\geq j=k+|T_C|>s+p_B$.
Since $A_B$ has period $p_B$ and agrees with $A_C$
on $[i,t)$, we have $A_C[s:t-p_B)=A_B[s:t-p_B)=A_B[s+p_B:t)=A_C[s+p_B:t)$
and $A_B[t]=A_C[t-p_B]\neq A_C[t]$.
As shown in the proof of \cref{lem:cycle-periodicity},
the rotation of $A_C$ starting at $s$ is
lexicographically smallest.
This rotation and the one starting at $s+p_B$
share a common prefix of length $t-p_B-s$
and differ in the next character.
Hence, $A_B[t]=A_C[t-p_B]<A_C[t]$.
Since $Z$ and $X$ share the prefix $A_B[s:t)=A_C[s:t)$
followed by $A_B[t]$ and $A_C[t]$, respectively,
$Z$ is lexicographically smaller than $X$.

Finally, we prove (iii).
If $e_C$ is an up-edge, $A_C$ and $A_B$ agree on
$[i,j)$ but differ at position $j$ by \eqref{eq:record}.
Thus, \cref{lem:periodic-agreement} implies
$|U_C|=j-i<p_C+p_B$.
Otherwise, $i=0$ and $k\leq 0$, so
$|U_C|=j\leq j-k=|T_C|$.
\end{proof}

\subparagraph*{Structure of the Star Forest}
We show that $\mathcal{F}$ is a directed star forest
with all arcs directed towards the centers.
Consider the insertion of an arc $C\to B$.
By construction, $C$ is isolated, and $B\neq C$
by \cref{lem:target-cycle}(i).
Since the first insertion condition in Step~2 of
\cref{fig:cycle-connection} requires $B$ to be isolated,
it suffices to show that $B$ has no outgoing arc
under the second condition.

Suppose $|U_C|>|T_C|+p_C$.
By \cref{lem:target-cycle}(iii), $e_C$ cannot be a
down-edge and hence is an up-edge with $|U_C|<p_C+p_B$.
Since $C$ is long, $|T_C|>p_C$, and thus
$2p_C<|T_C|+p_C<|U_C|<p_C+p_B$.
Hence, $p_C<p_B$.
Since cycles are processed in nondecreasing order
of cost, $B$ has not yet been processed and has
no outgoing arc.
Thus, each insertion either joins two isolated vertices
or adds a leaf to an existing star.

\subparagraph*{Windows in a Star}
Fix a nontrivial star of $\mathcal{F}$ with center $B$.
Let $C_1\to B$ be the first arc inserted into this star.
Then $e_1=e_{C_1}$, and $C_1$ has minimum cost among
the leaves by the processing order.
For every other leaf $C$, the second insertion condition
gives $|U_C|>|T_C|+p_C$.
By \cref{lem:representative-properties} and
\cref{lem:target-cycle}(iii), $T_C$ is then a proper
suffix of $U_C$ and $e_C$ is an up-edge.

\begin{lemma}
\label{lem:star-overlap}
Let $C,D$ be distinct leaves of a star with center $B$,
and suppose $e_C$ is an up-edge.
Suppose $e_C$ occurs strictly before $e_D$ in a repeated
traversal of $B$, with their sources represented by
$U_C=A_B[a:b)$ and $U_D=A_B[a':b')$, respectively.
Then $b-p_C<a'+p_D$.
\end{lemma}
\begin{proof}
Since both endpoints are nondecreasing along $B$
and traversing $e_C$ increments the right endpoint,
we have $a\leq a'$ and $b<b'$.
By \cref{lem:representative-properties},
we can shift the indices of $A_C$ and $A_D$ so that
$U_C=A_C[a:b)$ and $U_D=A_D[a':b')$.
Suppose $b-a'\geq p_C+p_D$.
Then $A_C[a':b)=A_B[a':b)=A_D[a':b)$.
Thus, $A_C$ and $A_D$ are identical by
\cref{lem:periodic-agreement}.
However, since $a'\leq b<b'$, we have $A_D[b]=A_B[b]$,
whereas $e_C$ appends $A_B[b]\neq A_C[b]$ by
\eqref{eq:record} and \cref{lem:cycle-periodicity},
a contradiction.
\end{proof}

Along the scan of $B$, write the source of $e_i$ as
$A_B[a_i:b_i)$, choosing $b_1=|V_1^+|$.
For every leaf $C\neq C_1$ with $e_C=e_1$,
we have $|T_C|+p_C<|U_C|=|U_{C_1}|$.
Thus, $|V_1^+|=\max\{|T_{C_1}|,|U_{C_1}|\}$.
By the arc insertion rule in Step~2 of
\cref{fig:cycle-connection},
\cref{lem:representative-properties}, and
\cref{lem:target-cycle}(iii), we obtain
\begin{equation}
\label{eq:star-start}
    b_1\leq p_B+p_{C_1},
    \qquad 0\leq a_1=b_1-|U_{C_1}|<p_{C_1}.
\end{equation}

\begin{lemma}
\label{lem:star-windows}
In $P=V_1^+A_B[b_1:b_m)$, every vertex associated
with $e_i$ occurs in a window ending at $b_i$.
When these windows are ordered by increasing $i$,
breaking ties by nonincreasing length, both endpoints
are nondecreasing.
\end{lemma}
\begin{proof}
By \cref{lem:representative-properties}, one of
$T_{C_1}$ and $U_{C_1}$ is a suffix of the other.
Thus, both are suffixes of $V_1^+$ and
$P[a_1:b_m)=A_B[a_1:b_m)$.
For every other leaf $C$ with $e_C=e_i$,
$T_C$ is a suffix of $U_C=P[a_i:b_i)$
and hence admits a window ending at $b_i$.
The right endpoints are nondecreasing by construction.
Let $a_i^+$ and $a_i^-$ denote the left endpoints
of $V_i^+$ and $V_i^-$, respectively.
For each fixed $i$, the left endpoints are
nondecreasing by the ordering of lengths,
with minimum $a_i^+$ and maximum $a_i^-$.
It therefore suffices to show that
$a_i^-<a_{i+1}^+$ for all $i<m$.
Let $V_{i+1}^+=T_D$.
Since $D\neq C_1$, the second arc insertion condition
gives $a_{i+1}^+>a_{i+1}+p_D$.
If $a_i^-\leq a_i$, then
$a_i^-\leq a_{i+1}<a_{i+1}^+$.
Otherwise, $V_i^-=T_C$ for some leaf $C$ since $|V_i^-|=b_i-a_i^-<b_i-a_i=|U_C|$, and thus $e_i=e_C$ is an up-edge by
\cref{lem:target-cycle}(iii).
Since $C$ is long, $a_i^-=b_i-|T_C|<b_i-p_C$.
Thus, applying \cref{lem:star-overlap} to
$e_i=e_C$ and $e_{i+1}=e_D$ gives
$a_i^-<b_i-p_C<a_{i+1}+p_D<a_{i+1}^+$.
\end{proof}

\subparagraph*{Connectivity and Cost}
We now establish connectivity and bound the additional cost.

\begin{lemma}
\label{lem:connectivity}
The cycles in $\mathcal{C}$ and the closed walks
added in \cref{fig:cycle-connection}
form a multigraph admitting an Euler tour
that visits $\varepsilon$ and every vertex in $S$.
\end{lemma}
\begin{proof}
Adding closed walks preserves balance, i.e., equal
indegree and outdegree at every vertex.
It remains to show that the resulting multigraph
connects all cycles to $\varepsilon$.

Consider a nontrivial star in $\mathcal{F}$ centered at $B$.
By \cref{lem:star-windows}, all vertices associated with
$e_i$ share a right endpoint in $P$.
Thus $V_i^+\leadsto V_i^-$ visits them all by deleting
leading characters.
The added walk therefore visits $\varepsilon$,
$U_{C_1}$ on $B$, and $T_C$ on every leaf $C$.

It remains to consider isolated vertices of $\mathcal{F}$.
Every isolated short cycle $C$ is connected to
$\varepsilon$, since $U_C=\varepsilon$.
Suppose some cycle is disconnected from $\varepsilon$.
Every such cycle is long and isolated in $\mathcal{F}$.
Among all down-edges of such cycles, choose one with
lexicographically smallest source $X$, and let $C$
be the cycle containing it.
The added closed walk $U_C\leadsto T_C\leadsto U_C$
connects $C$ to the cycle $B$ containing $e_C$.
Thus, $B$ is also disconnected from $\varepsilon$
and hence isolated in $\mathcal{F}$.
Since both $C$ and $B$ remained isolated,
the first condition for inserting the arc $C\to B$
in Step~2 of \cref{fig:cycle-connection} implies
$|T_C|>p_C+p_B$.
By \cref{lem:target-cycle}(ii), $B$ contains
a down-edge source lexicographically smaller than $X$,
contradicting the choice of $X$.
\end{proof}

\begin{lemma}
\label{lem:additional-cost}
Each closed walk added in Step~3 of
\cref{fig:cycle-connection} costs at most the total
cost of the cycles in the corresponding weakly
connected component of $\mathcal{F}$.
\end{lemma}
\begin{proof}
Let $C$ be an isolated cycle.
If $C$ is short, the cost is $|T_C|\leq p_C$.
Otherwise, let $Y^+$ and $Y^-$ be the longer and
shorter of $T_C,U_C$, respectively.
By \cref{lem:representative-properties} and the failure
of the second insertion condition, $Y^-$ is a suffix
of $Y^+$ and $|Y^+|-|Y^-|\leq p_C$.
Thus, $Y^+\leadsto Y^-$ is free.
By periodicity, $Y^+[0:|Y^+|-p_C)$ is a suffix of $Y^-$,
so $Y^-\leadsto Y^+$ costs at most $p_C$.

For a nontrivial star with center $B$, let
$L=p_B+\sum_{C\to B}p_C$.
By \cref{lem:star-windows}, both endpoints are
nondecreasing in visit order.
Since down-edges advance the left endpoint at zero cost
and up-edges advance the right endpoint at unit cost,
retaining the overlap of consecutive windows costs
at most the increase in the right endpoint.
Using the longest suffix--prefix overlap can only
reduce this cost.
Since the return to $\varepsilon$ is free, the walk costs
at most $b_1+\sum_{i=1}^{m-1}(b_{i+1}-b_i)=b_m$.
Thus, it remains to consider the case $b_m>L$.
Since $b_1\leq p_B+p_{C_1}\leq L$ by
\eqref{eq:star-start}, we have $m>1$.
Thus, $e_m=e_C$ for some leaf $C\neq C_1$,
and $e_C$ is an up-edge by the second insertion
condition and \cref{lem:target-cycle}(iii).
The next occurrence of $e_1$ has left endpoint $a_1+p_B$.
Applying \cref{lem:star-overlap} to these two occurrences gives
\[
    b_1\leq L-p_C<b_m-p_C<a_1+p_B+p_{C_1}<L,
\]
where $a_1<p_{C_1}\leq p_C$.
Thus, $0\leq L-p_B-p_{C_1}-p_C<a_1<p_{C_1}$.
Since $C_1$ has minimum cost among the leaves,
there are no other leaves.
Moreover, $a_1>0$ implies $|T_{C_1}|>|U_{C_1}|$,
so the added closed walk is
$\varepsilon\leadsto T_{C_1}\leadsto U_{C_1}
\leadsto T_C\leadsto\varepsilon$.
Since $|U_C|>|T_C|+p_C$, shifting the window of $T_C$
left by $p_C$ keeps it within $U_C$.
By the $p_C$-periodicity of $U_C$, the shifted window
represents the same string.
It still starts after $a_m\geq a_1$ and ends at
$b_m-p_C>b_1$, preserving the endpoint order.
Thus, the walk costs at most $b_m-p_C<L$.
\end{proof}

\subsection{Linear Time Implementation}
\label{sec:cycle-connection-linear-time}
We show that each step of \cref{fig:cycle-connection}
can be implemented in $O(n)$ time.
For Step~1, following the proof of the existence of
records in \cref{sec:connectivity-and-cost}, we construct
the records while evaluating the periodicity rule
in Step~1 of \cref{fig:cycle-construction}.
If condition~(b) fails, we retain a violating down-edge.
When computing $M(\beta)$ as described in
\cref{sec:linear-time-cycle-construction},
we also store an up-edge attaining this maximum
whenever $M(\beta)>0$.
If condition~(c) fails, we retrieve such an edge
and shift both endpoints by a multiple of $p$
in $O(1)$ time to satisfy \eqref{eq:record}.
If both conditions hold, we use the down-edge leaving $w$.
Thus, constructing all records preserves the $O(n)$
total running time of evaluating the periodicity rule.

For Step~2, we bucket-sort the cycles by cost in
$O(n)$ time, since $W\leq\OPT(S)\leq n$.
A single traversal of each cycle $C$ determines
whether it is short and, if so, selects $T_C$
in $O(p_C)$ time.
For each long cycle $C$, we find the lexicographically
smallest down-edge source $X$ in $O(p_C)$ time.
Using an LCE query, we compare two sources in constant
time by comparing their first mismatching characters
or their lengths if one is a prefix of the other.
The backward traversal to find a record and select
$T_C$ also takes $O(p_C)$ time.
Identifying $B$, checking the arc insertion conditions,
and associating vertices with $e_C$ take constant time.
Thus, Step~2 takes $O(n)$ time since
$\sum_{C\in\mathcal{C}}p_C=W\leq n$.

For Step~3, a single traversal of each star center
suffices to enumerate the edges with associated vertices
and determine $V_i^+$ and $V_i^-$ for each such edge
in $O(n)$ total time.
Each nontrivial star with center $B$ requires $O(p_B)$
transitions $v\leadsto w$, and each isolated vertex
requires only two, giving $O(n)$ transitions in total.
Every intermediate vertex of $v\leadsto w$ is either
a suffix of $v$ or a prefix of $w$ and hence a substring
of an input string, even if it lies outside
$\Pre(S)\cup\Suf(S)$.
We represent each such vertex by its starting position
and length in the concatenated string and reuse the
LCE data structure from
\cref{sec:linear-time-cycle-construction}.
To compute $v\leadsto w$, we examine the suffixes of $v$
in decreasing order of length until finding one that
is a prefix of $w$.
Each test takes constant time using an LCE query,
and each unsuccessful test corresponds to a down-edge
traversal.
By \cref{lem:additional-cost}, the added closed walks
together contain at most $W$ up-edges and as many
down-edges, so constructing them takes $O(n)$ time.
Finally, to identify vertices representing the same
string before computing the Euler tour, we assign IDs
to the original and newly encountered vertices together
in $O(n)$ time as in
\cref{sec:linear-time-cycle-construction}.
Thus, Step~3 takes $O(n)$ total time.

\paragraph*{Disclosure of AI Usage}
Through discussions with the authors, ChatGPT proposed
the initial versions of our algorithm and its proof.
The authors critically reviewed, corrected, and
simplified both the algorithm and its proof and revised
the exposition based on their own understanding.
They take full responsibility for the content of this paper.



\bibliography{lipics-v2021-sample-article}

\appendix

\end{document}